\documentclass[journal]{IEEEtran}
\usepackage{amsmath,amssymb,booktabs,array,graphicx,cite}
\usepackage{microtype}
\usepackage[hidelinks]{hyperref}
\usepackage{color,tikz,flafter}
\usepackage[nocheckfootnote]{flushend}
\AtEndDocument{\flushcolsend}
\usetikzlibrary{arrows.meta,calc}
\graphicspath{{figures/}}
\newcommand{\R}{\mathbb R}
\newcommand{\norm}[1]{\left\lVert#1\right\rVert}

\hypersetup{pdftitle={Physics-Informed Demand Learning for Outage Identification With Sparse Distribution Measurements: A Synthetic Nine-Bus Case Study},pdfauthor={Bo Tu and Shambhu Marasini}}
\begin{document}
\title{Physics-Informed Demand Learning for Outage Identification With Sparse Distribution Measurements: A Synthetic Nine-Bus Case Study}
\author{Bo~Tu and Shambhu~Marasini\thanks{The authors are with the School of Electrical Engineering and Computer Science, University of North Dakota, Grand Forks, ND, USA (e-mail: bo.tu@und.edu, shambhu.marasini@und.edu).}}
\maketitle

\begin{abstract}
On sparsely metered rural feeders, a drop in source power alone may not show which branch has opened, because the demand of each load is not measured.
This paper proposes a physics-informed method for identifying single-branch outages when individual demand records are scarce.
Linear regression predicts each load's demand from a cold index and the hour of day.
A linearized power-flow model maps predicted demands to source power and squared voltage magnitude, allowing measurements from normal service to inform training even when individual demands are unknown.
The method scores normal service and each candidate outage by the weighted sum of squared measurement residuals and squared demand adjustments. It selects the scenario with the lowest score.
We evaluated the method in five runs on a synthetic nine-bus feeder with two meters.
Relative to training on demand records alone, physics-informed training increased mean open-branch identification accuracy from 67.9\% to 73.9\% with four complete demand records and from 71.7\% to 74.9\% with eight.
In both cases, the gain was largest in the coldest third of the cold-index range.
\end{abstract}

\begin{IEEEkeywords}
Demand estimation, distribution feeders, outage identification, physics-informed learning, sparse measurements.
\end{IEEEkeywords}

\section{Introduction}\label{sec:intro}
\begin{figure}[!t]
\centering
\includegraphics[width=0.5\columnwidth]{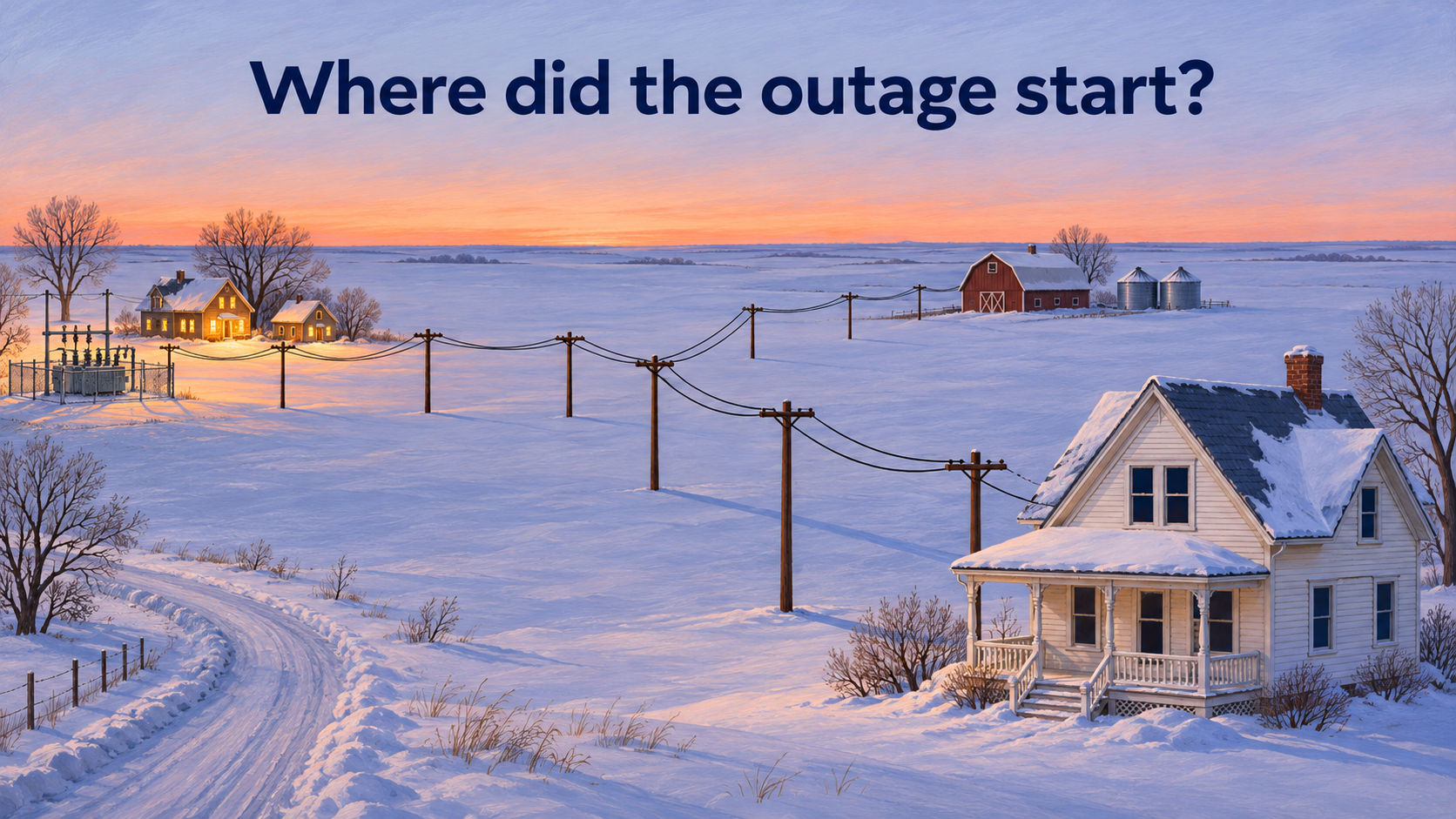}
\caption{A winter outage in rural North Dakota. The house on the right has lost power. The utility has readings from the house and the substation, but none from the farm. (Generated by Chatgpt)}
\label{fig:outageexample}
\end{figure}
\IEEEPARstart{N}{orth} Dakota's rural electric cooperatives reported an average of 3.2 meters per mile of line in 2023~\cite{ndarec}. A smart meter can report an outage~\cite{nickell}, but a single report may leave the open branch uncertain. In Fig.~\ref{fig:outageexample}, an opening upstream of the split disconnects both the house and the farm. An opening on the house branch spares the farm. Without a farm reading, distinguishing the two cases depends on how much power the farm would draw if supplied.

\emph{Outage identification.} Sevlian et al.\ combine nodal load forecasts with line flows to detect multiple outages on radial feeders~\cite{sevlian}. With few flow meters~\cite{alnajjab}, sensor placement affects which outages can be distinguished~\cite{samudrala}. Other methods jointly estimate topology and outages on unbalanced feeders~\cite{gandluru,soltani}, while Bayesian networks combine evidence across loops~\cite{liu}.

Pu et al.\ use simulated outages to train predictors for sparsely metered feeders~\cite{pu}. Yuan et al.\ learn normal smart-meter patterns and flag anomalous zones~\cite{yuan}. Xiao et al.\ detect changes in the distribution of voltage increments~\cite{xiao}.

\emph{Demand and state estimation.} Individual demand profiles can be inferred from aggregate readings and customer peaks~\cite{ramos}. For state estimation, de Jongh et al.\ disaggregate transformer readings using weather, time and device locations~\cite{dejongh}. In physics-informed learning~\cite{raissi,karniadakis,huang}, power-flow residuals can guide the training of state estimators~\cite{ostrometzky,habib,liang}. Other approaches learn pseudo-measurements through a state estimator~\cite{delavarga} or locate faults with few fault labels~\cite{ppgn}.

\emph{Contribution.} We study how to learn the load forecasts used for outage identification when individual demand records are scarce. We fit demand regressions to normal-service data by matching individual demands where available and meter readings at every snapshot. The same linearized power-flow model then scores each candidate opening and normal service from a single snapshot. Training requires no outage labels. Each meter constrains at most three combinations of regression coefficients, which explains why some individual records remain necessary. On a synthetic nine-bus feeder, localization improves most with few demand records and a high cold index.

\section{System Model and Problem Formulation}\label{sec:problem}

\subsection{Feeder Graph and Operating Scenarios}\label{sec:graph}

We model the radial feeder as a tree $\mathcal G(\mathcal N,\mathcal E)$ with a source at bus~$0$. The bus and branch sets are $\mathcal N=\{0,1,\ldots,m\}$ and $\mathcal E=\{e_1,\ldots,e_m\}$. Branch $e_j=(i,j)$ connects each load bus~$j$ to its parent~$i$.
Let $\mathcal P(j)$ denote the set of branches on the unique path from the source to bus~$j$.

\begin{figure}[!t]
\centering
\begin{tikzpicture}[x=32pt,y=29pt,font=\fontsize{8}{9.5}\selectfont,
 every node/.style={inner sep=0pt},
 src/.style={draw,fill=black,minimum size=4.8pt},
 bus/.style={circle,draw,fill=black,minimum size=4.8pt,line width=.55pt},
 off/.style={bus,fill=white},
 br/.style={line width=.55pt}, path/.style={line width=1.55pt},
 contact/.style={circle,draw,fill=white,minimum size=2.1pt,line width=.45pt}]
\foreach \dx/\panel in {0/a,127/b}{
 \begin{scope}[xshift=\dx pt]
  \foreach \j in {0,...,3}{\coordinate (n\j) at (\j,0);}
  \foreach \j/\x in {4/1,5/2,6/3}{\coordinate (n\j) at (\x,-1);}
  \draw[br] (n1)--(n4) (n2)--(n5);
  \ifnum\pdfstrcmp{\panel}{a}=0
   \draw[path] (n0)--(n1)--(n2)--(n3)--(n6);
   \foreach \j in {2,3,5,6}{\node[bus] at (n\j) {};}
  \else
   \draw[br] (n0)--(n1)--(1.32,0) (1.68,0)--(n2)--(n3)--(n6);
   \draw[br] (1.32,0)--(1.64,.23);
   \foreach \x in {1.32,1.68}{\node[contact] at (\x,0) {};}
   \foreach \j in {2,3,5,6}{\node[off] at (n\j) {};}
  \fi
  \node[src] at (n0) {};
  \foreach \j in {1,4}{\node[bus] at (n\j) {};}
  \foreach \j in {0,...,3}{\node[above=5pt] at (n\j) {$\j$};}
  \foreach \j in {4,5,6}{\node[below=5pt] at (n\j) {$\j$};}
  \foreach \j/\x in {1/.5,2/1.5,3/2.5}{\node[below=3pt] at (\x,0) {$e_{\j}$};}
  \foreach \j/\x in {4/1,5/2,6/3}{\node[right=3pt] at (\x,-.53) {$e_{\j}$};}
  \node at (1.64,-1.78) {(\panel)};
 \end{scope}
}
\end{tikzpicture}
\caption{Source connectivity in a radial feeder with source bus~$0$ (square) and six load buses (numbered circles).
(a) In normal service, the thick branches trace the path $\mathcal P(6)=\{e_1,e_2,e_3,e_6\}$.
(b) With $e_2$ open, the filled circles indicate the supplied load buses $\mathcal M_2=\{1,4\}$.}
\label{fig:feedersketch}
\end{figure}
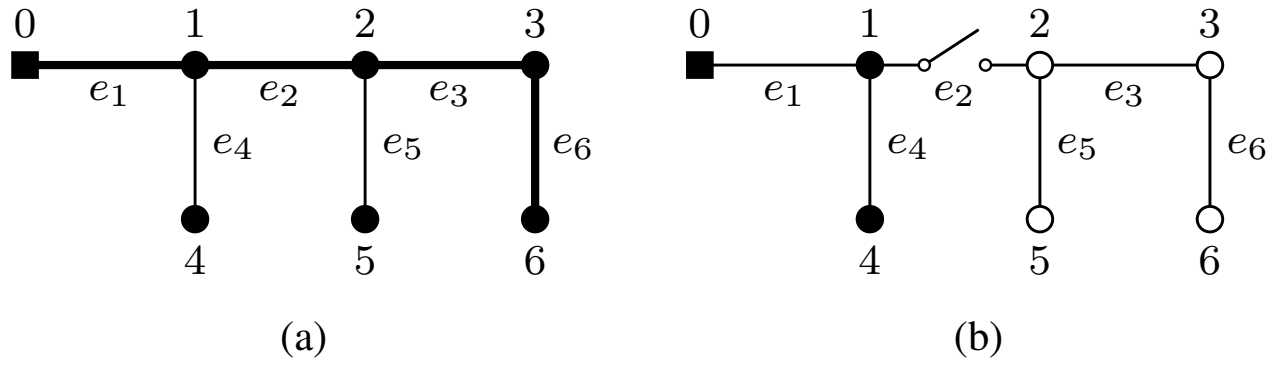

We assume that at most one branch is open.
Scenario $z=0$ denotes normal service. In scenario $z\in\{1,\ldots,m\}$, only branch~$e_z$ is open.
The supplied load buses in scenario~$z$ form a set $\mathcal M_z$.
Fig.~\ref{fig:feedersketch} shows how opening one branch disconnects the buses downstream.

Each load~$j$ has a known nominal active demand $s_j>0$.
Its underlying demand $d_j\ge0$ is the active power it would draw if supplied, and $d=(d_1,\ldots,d_m)^\top$ collects these demands.

\subsection{Measurements and Historical Data}\label{sec:snapshot}

The feeder has $q$ measurement channels. One measures the active power $P_0$ delivered by the source, and the other $q-1$ measure squared voltage magnitude $v_\ell$ at load buses $\ell_1,\ldots,\ell_{q-1}$.
Together they give the reading vector $y\in\R^q$ as
\begin{equation}
 y=\bigl(P_0,v_{\ell_1},\ldots,v_{\ell_{q-1}}\bigr)^\top+\epsilon  ,
 \label{eq:measurementvector}
\end{equation}
where $\epsilon\in\R^q$ is zero-mean measurement noise.
We consider sparse measurements, with fewer channels than loads ($q<m$).

We define a snapshot $(c,h,y)$ as the record of the cold index $c\in\mathbb{R}^+$, the hour of day $h\in[0,24)$, and the meter readings $y$ at the same time.
The dimensionless cold index measures heating demand and increases as outdoor temperature falls.

The historical data consist of $N_E$ snapshots $(c_n,h_n,y_n)$ from confirmed normal service ($z=0$), where $n=1,\ldots,N_E$.
For $N_L$ of them, a complete demand record also exists, giving the demand $d_{j,n}$ of every load~$j$ at that time. We call these snapshots labeled and number them first, $n=1,\ldots,N_L$.
The other $N_E-N_L$ snapshots have no demand record.
Limited instrumentation and communication delays can restrict access to simultaneous customer readings~\cite{dehghanpour,kemal}.

\subsection{Linearized Power-Flow Measurement Model}\label{sec:measmodel}

We use a single-phase feeder model with constant-power loads.
The branch resistances $r_{ij}$ and reactances $x_{ij}$ are known, and the source has a known, fixed squared voltage magnitude $v_0$.
Each load~$j$ draws reactive power $\kappa d_j$, where $\kappa$ is the known ratio of reactive to active power.

We neglect the squared-current terms in the radial branch-flow equations~\cite{baran,farivar}. In this approximation the branches have no losses.
The active power $P_{ij}$ on a branch is therefore the sum of the demands of the supplied loads downstream, and the reactive power on that branch is $\kappa P_{ij}$.
The drop in squared voltage magnitude across a closed branch $(i,j)$ is then
\begin{equation}
v_i-v_j=2\bigl(r_{ij}+\kappa x_{ij}\bigr)P_{ij}.
\label{eq:linflow}
\end{equation}

At a supplied sensor bus~$\ell$, we obtain $v_\ell$ by subtracting the drops in~\eqref{eq:linflow} along $\mathcal P(\ell)$ from $v_0$.
A supplied load~$k$ contributes to those drops only on branches shared by $\mathcal P(k)$ and $\mathcal P(\ell)$.
At a disconnected bus the voltage is zero, although the reported reading still includes the noise in~\eqref{eq:measurementvector}.
These relations give
\begin{equation}
\begin{aligned}
P_0&=\sum_{k\in\mathcal M_z}d_k,\\
v_\ell&=\begin{cases}v_0-\sum\limits_{k\in\mathcal M_z}w_{\ell,k}\,d_k,&\ell\in\mathcal M_z,\\[2pt] 0,&\ell\notin\mathcal M_z,\end{cases}\\
\text{where } w_{\ell,k}&=2\!\sum_{(i,j)\in\mathcal P(\ell)\cap\mathcal P(k)}\bigl(r_{ij}+\kappa x_{ij}\bigr).
\end{aligned}\label{eq:pathvoltage}
\end{equation}
When both buses are supplied, $w_{\ell,k}$ gives the decrease in $v_\ell$ per unit of demand at load~$k$.

Each line of~\eqref{eq:pathvoltage} is a constant plus a weighted sum of demands.
To write these sums over all $m$ loads, we give each disconnected load the weight zero.
Stacking the $q$ lines and adding the noise in~\eqref{eq:measurementvector} gives
\begin{equation}
y=a_z+H_zd+\epsilon,
\label{eq:map}
\end{equation}
where $a_z\in\R^q$ contains the constant terms and each row of $H_z\in\R^{q\times m}$ gives the demand coefficients for one meter.
In normal service, these are
\begin{equation}
a_0=\begin{bmatrix}0\\ v_0\\ \vdots\\ v_0\end{bmatrix},\quad
H_0=\begin{bmatrix}1&\cdots&1\\
-w_{\ell_1,1}&\cdots&-w_{\ell_1,m}\\
\vdots&&\vdots\\
-w_{\ell_{q-1},1}&\cdots&-w_{\ell_{q-1},m}\end{bmatrix}.
\label{eq:normalmodel}
\end{equation}
To obtain $H_z$ for an open branch~$e_z$, start with $H_0$ and set to zero the columns for disconnected loads and the rows for disconnected voltage sensors.
To obtain $a_z$, set the entries of $a_0$ for disconnected sensors to zero.

\subsection{Problem Formulation}\label{sec:task}
Given one new snapshot $(c,h,y)$, we seek to identify which branch, if any, is open.
The result is an estimate $\hat z\in\{0,1,\ldots,m\}$ of the scenario index~$z$, where $\hat z=0$ indicates normal service. For $\hat z>0$, we report branch~$e_{\hat z}$ as open and the load buses outside $\mathcal M_{\hat z}$ as disconnected.

For this snapshot, both the branch statuses and the underlying demand $d$ are unknown.
By~\eqref{eq:pathvoltage}, the source power equals the total demand of the supplied loads, so two scenarios with different demands can give the same source power. With few voltage sensors, the readings alone may not distinguish the scenarios.
To help distinguish them, we estimate the demand from $(c,h)$ using the historical data.
Because these data come only from normal service, we assume that the relationship between $(c,h)$ and the demand a load would draw if supplied is the same in every scenario.

\section{Proposed Method}\label{sec:method}

\subsection{Physics-Informed Demand Learning}\label{sec:demandlearning}

Hourly demand depends on weather and time~\cite{hong2010regression,luo2018forecasting}. Electric heating increases sensitivity to cold~\cite{cold}.
We therefore predict each load's demand from the cold index $c$ and hour $h$ by linear regression.
For each load, the regression predicts demand as a fraction of its nominal value, which puts the coefficients of loads of different sizes on the same scale. Multiplying that fraction by $s_j$ gives the predicted demand for load~$j$ in historical snapshot~$n$,
\begin{equation}
\hat d_{j,n}\mathrel{:=}s_j\bigl(\theta_{j,0}+\theta_{j,c}c_n+\theta_{j,h}h_n\bigr),\quad j=1,\ldots,m,
\label{eq:regression}
\end{equation}
where $\theta_{j,0}$, $\theta_{j,c}$, and $\theta_{j,h}$ are the regression coefficients of load~$j$.
We collect the $3m$ coefficients in $\theta$ and define $\hat d_n\mathrel{:=}f_\theta(c_n,h_n)$ as the vector of the $m$ predicted demands.

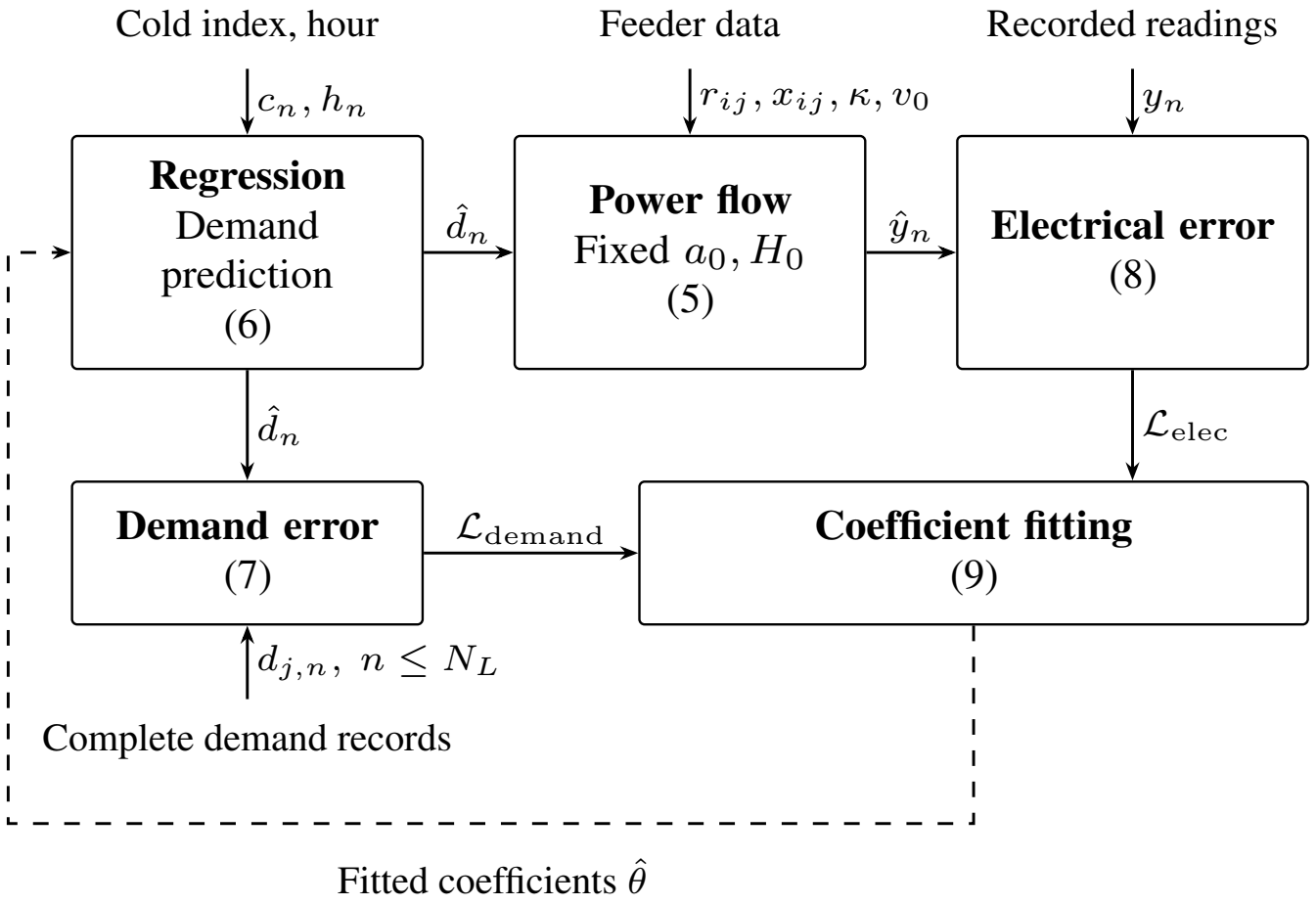
\begin{figure}[!t]
\centering
\begin{tikzpicture}[x=1in,y=1in,text=black,
 font=\fontsize{8}{9.5}\selectfont,
 box/.style={draw=black,line width=.45pt,rounded corners=1pt,
  align=center,text width=.85in,inner sep=3pt,minimum height=.62in},
 flow/.style={-{Stealth[length=3.5pt]},draw=black,line width=.55pt},
 input/.style={align=center,font=\fontsize{7.5}{9}\selectfont},
 carry/.style={font=\fontsize{7.5}{9}\selectfont,inner sep=1.5pt}]
\node[box] (demand) at (.6065,1.00) {\textbf{Regression}\\Demand prediction\\\eqref{eq:regression}};
\node[box] (physics) at (1.7845,1.00) {\textbf{Power flow}\\Fixed $a_0,H_0$\\\eqref{eq:normalmodel}};
\node[box] (meter) at (2.9625,1.00) {\textbf{Electrical error}\\\eqref{eq:elecloss}};
\node[input] (weather) at (.6065,1.60) {\strut Cold index, hour};
\node[input] (feeder) at (1.7845,1.60) {\strut Feeder data};
\node[input] (records) at (2.9625,1.60) {\strut Recorded readings};
\draw[flow] (weather.south)--node[carry,right]{$c_n,h_n$}(demand.north);
\draw[flow] (feeder.south)--node[carry,right]{$r_{ij},x_{ij},\kappa,v_0$}(physics.north);
\draw[flow] (records.south)--node[carry,right]{$y_n$}(meter.north);
\draw[flow] (demand.east)--node[carry,above]{$\hat d_n$}(physics.west);
\draw[flow] (physics.east)--node[carry,above]{$\hat y_n$}(meter.west);
\node[box,minimum height=.38in] (labels) at (.6065,.20) {\textbf{Demand error}\\\eqref{eq:demandloss}};
\node[box,minimum height=.38in,text width=1.696in] (fit) at (2.5395,.20)
 {\textbf{Coefficient fitting}\\\eqref{eq:training}};
\node[input] (labeldata) at (.6065,-.30) {\strut Complete demand records};
\draw[flow] (demand.south)--node[carry,right]{$\hat d_n$}(labels.north);
\draw[flow] (labeldata.north)--node[carry,right]{$d_{j,n},\ n\le N_L$}(labels.south);
\draw[flow] (labels.east)--node[carry,above]{$\mathcal L_{\rm demand}$}(fit.west);
\draw[flow] (meter.south)--node[carry,right]{$\mathcal L_{\rm elec}$}(fit.north -| meter.south);
\draw[flow,dashed] (fit.south)--(2.5395,-.52)--(-.03,-.52)--(-.03,1.00)--(demand.west);
\node[input] at (1.26,-.66) {Fitted coefficients $\hat\theta$};
\end{tikzpicture}
\caption{Training the demand predictor. Complete demand records provide the demand error. All historical snapshots provide meter readings for the electrical error. The dashed arrow returns the fitted coefficients to the regression.}
\label{fig:physicsdesign}
\end{figure}

As shown in Fig.~\ref{fig:physicsdesign}, the coefficients $\theta$ are learned from two kinds of historical data.
Only the $N_L$ labeled snapshots record the demands themselves, whereas all $N_E$ snapshots record meter readings.
Because the historical snapshots come from normal service, the model in~\eqref{eq:map} with $z=0$ gives the predicted readings $\hat y_n\mathrel{:=}a_0+H_0\hat d_n$.

The \emph{demand error} compares predicted and recorded demand at each load in the $N_L$ labeled snapshots,
\begin{equation}
\mathcal L_{\rm demand}(\theta)=\frac{1}{N_Lm}\sum_{n=1}^{N_L}\sum_{j=1}^m
\left(\frac{\hat d_{j,n}-d_{j,n}}{s_j}\right)^2 .
\label{eq:demandloss}
\end{equation}
Dividing by $s_j$ expresses each error relative to that load's nominal demand. Because each load is compared with its own record, errors at different loads cannot cancel.

The \emph{electrical error} compares the predicted readings $\hat y_n$ with the observed readings $y_n$ in all $N_E$ historical snapshots, including those without demand records,
\begin{equation}
\mathcal L_{\rm elec}(\theta)=\frac{1}{N_Eq}\sum_{n=1}^{N_E}
\norm{W\bigl(\hat y_n-y_n\bigr)}^2 .
\label{eq:elecloss}
\end{equation}
The diagonal matrix $W$ makes power and voltage errors comparable. Before training, we choose a scale for each meter and use its reciprocal as the diagonal entry.

Each of the $q$ channels measures a weighted sum of demands plus an offset, so by~\eqref{eq:regression} its predicted reading has one intercept and two slopes.
The meter readings can therefore constrain at most $3q$ independent combinations of the $3m$ coefficients.
Because $q<m$, individual demand records are needed to separate the contributions of loads that the meters measure together.

We therefore choose the coefficients that minimize the weighted sum of the two errors,
\begin{equation}
\hat\theta=\arg\min_{\theta}
\bigl[\mathcal L_{\rm demand}(\theta)+\lambda_e\mathcal L_{\rm elec}(\theta)\bigr].
\label{eq:training}
\end{equation}
The weight $\lambda_e\geq 0$ sets the contribution of the meter readings. Setting $\lambda_e=0$ gives the label-only model.
Because $a_0$ and $H_0$ are fixed, each residual in~\eqref{eq:demandloss} and~\eqref{eq:elecloss} is a constant plus a weighted sum of the regression coefficients, so we solve~\eqref{eq:training} by linear least squares.
The fit is unique if at least three labeled snapshots have input pairs $(c_n,h_n)$ that do not lie on a single straight line, because the demand error then determines the three coefficients of every load.

To avoid unrealistically low predictions for a new snapshot $(c,h)$, we set the minimum prediction for load~$j$ to $\beta s_j$, where $\beta>0$ is a small fraction of nominal demand,
\begin{equation}
\hat d_j\mathrel{:=}\max\{[f_{\hat\theta}(c,h)]_j,\,\beta s_j\},\quad j=1,\ldots,m.
\label{eq:prediction}
\end{equation}
This lower bound applies only to the prediction. The underlying demand $d_j$ can be zero.

\subsection{Outage Identification Using Predicted Demand}\label{sec:scoring}
For each scenario~$z$, we compare the observed readings $y$ with the readings predicted by~\eqref{eq:map} using the same initial demand estimate $\hat d$ from~\eqref{eq:prediction}.

Because $\hat d$ is only a prediction, we allow the unknown demand $d$ to differ from it.
However, because $q<m$, the readings alone do not determine $d$, and more than one scenario can match them.
We penalize deviations from predicted demands, which serve as pseudo-measurements. State estimators can account for correlated errors~\cite{corr} or reweight plausible demand scenarios~\cite{context}.
For scoring, we assume that prediction errors at different loads are uncorrelated and that the standard deviation at load~$j$ is $\sigma s_j$. The fraction $\sigma>0$ is fixed across loads and snapshots. The resulting error covariance matrix is
\begin{equation}
\Sigma\mathrel{:=}\sigma^2\operatorname{diag}(s_1^2,\ldots,s_m^2).
\label{eq:uncertainty}
\end{equation}
Let $R$ be the diagonal matrix of meter noise variances, each assumed positive. The scales in $W$ apply only during training.

The score $J(z)$ is the minimum weighted sum of squared measurement residuals and squared demand adjustments over nonnegative demands,
\begin{equation}
\begin{aligned}
J(z)=\min_{d\ge0}\;&(y-a_z-H_zd)^\top R^{-1}(y-a_z-H_zd)\\
&+(d-\hat d)^\top\Sigma^{-1}(d-\hat d).
\end{aligned}\label{eq:score}
\end{equation}
A larger $\sigma$ allows greater deviations from $\hat d$ for the same penalty.

Without the constraint,~\eqref{eq:score} is a linear least-squares problem, so we solve it in that form first for each scenario.
If no resulting demand is negative, this solution also solves~\eqref{eq:score}. Otherwise, we solve~\eqref{eq:score} using nonnegative least squares~\cite{lawson}.
Finally, we select the scenario with the lowest score, $\hat z=\arg\min_zJ(z)$, and choose the lower index in a tie.
If two scores are close, the readings provide little basis for choosing between those scenarios under the model.

\section{Case Study Setup}\label{sec:design}
Table~\ref{tab:settings} lists the settings of the case study.

\begin{table}[!t]
\caption{Case Study Settings}
\label{tab:settings}
\centering
\footnotesize
\begin{tabular*}{\columnwidth}{@{\extracolsep{\fill}}ll@{}}
\toprule
Parameter & Value \\
\midrule
Reactance-to-resistance ratio $x_{ij}/r_{ij}$ & 0.6 \\
Reactive-to-active power ratio $\kappa$ & 0.35 \\
Squared source voltage magnitude $v_0$ & 1 p.u. \\
Noise standard deviation of $P_0$ & 0.005 p.u. \\
Noise standard deviation of $v_8$ & 0.0015 p.u. \\
\midrule
Cold index $c$ & uniform on $[0,1.6]$ \\
Hour $h$ & uniform on $[0,24)$ \\
Starting relative demand $d_j/s_j$ & 0.70 \\
Minimum relative demand & 0.10 \\
Random seeds of the five runs & 17, 29, 43, 59, 71 \\
Training snapshots $N_E$ & 1024 \\
Labeled snapshots $N_L$ & 4, 8, 16, 32, 128 \\
Test snapshots per run & 3000 \\
Probability of normal service & 0.2 \\
Probability of each outage & 0.1 \\
\midrule
Weight $\lambda_e$ & 0.1 \\
Prediction floor $\beta$ & 0.05 \\
Error fraction $\sigma$ & 0.15 \\
Training scales in $W$ for $P_0$, $v_8$ & 0.30, 0.03 p.u. \\
\bottomrule
\end{tabular*}
\end{table}

\subsection{Synthetic Nine-Bus Feeder}

\begin{figure}[!tb]
\centering\includegraphics[width=0.6\columnwidth]{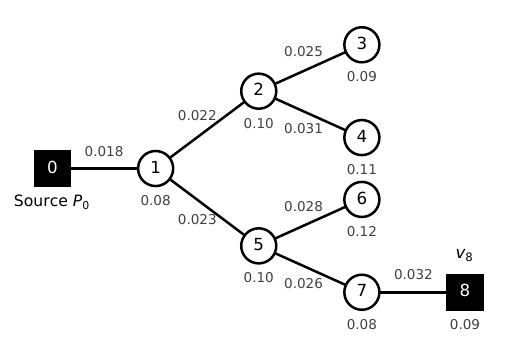}
\caption{Synthetic nine-bus feeder. Values below load buses are nominal active demands. Values beside branches are resistances. Both are in per unit. Black squares mark the metered buses.}
\label{fig:ninebus}
\end{figure}

We test our method on the feeder in Fig.~\ref{fig:ninebus}, where Bus~0 supplies eight loads ($m=8$), so we compare normal service with eight single-branch outages.

The two meter channels ($q=2$) record source active power $P_0$ and squared voltage magnitude $v_8$ at bus~8.
We generate readings from~\eqref{eq:map}. We add independent, zero-mean Gaussian noise with the standard deviations in Table~\ref{tab:settings}.
The corresponding variances form the diagonal of $R$ in~\eqref{eq:score}.
Using the same model for simulation and scoring leaves linearization error~\cite{taheri} untested.

\subsection{Training and Test Data}
We draw the cold index $c$ and the hour $h$ uniformly from the ranges in Table~\ref{tab:settings}.
Each load's relative demand $d_j/s_j$ starts at 0.70. We add a heating term that rises with $c$ and levels off, and a sinusoidal daily cycle. Both vary by load.
The upper limit of $c$ is arbitrary because $c$ is dimensionless; at $c=1.6$ the mean relative demand ranges from 1.08 to 2.40 across loads.
We also add unobserved variation shared within two groups (loads~1--4 and loads~5--8), along with common and load-specific noise. The diagonal covariance in~\eqref{eq:uncertainty} ignores these shared disturbances.
We set a minimum of 0.10 for the simulated relative demand. The linear predictor in~\eqref{eq:regression} cannot reproduce the heating curve or the daily cycle exactly.

We use five runs. Each run has $N_E$ normal-service training snapshots.
We vary the number of labeled snapshots, $N_L$, using the first $N_L$ snapshots each time.

For testing, we divide the cold-index range into three equal intervals and sample one third of the test snapshots uniformly from each.
For each test snapshot, we draw the operating scenario independently of demand, with the probabilities in Table~\ref{tab:settings}.

\subsection{Training Variants and Evaluation Metrics}\label{sec:baselines}
At each $N_L$, we compare two ways of fitting~\eqref{eq:regression}.
The label-only model uses $\lambda_e=0$ in~\eqref{eq:training}. The physics-informed model uses $\lambda_e=0.1$ and both readings in~\eqref{eq:elecloss}.
This comparison cannot separate the effect of the power-flow model from that of the additional training data.

The training scales in $W$ are the Euclidean norms of the rows of $H_0\operatorname{diag}(s_1,\ldots,s_m)$, rounded to one significant digit.

For both models, we score each scenario using $P_0$ and $v_8$ in~\eqref{eq:score} with $\sigma$ fixed before training.
Within each run, both models use the same test snapshots and meter noise.
We compute the normalized root-mean-square error (NRMSE) of demand from the relative errors $(\hat d_j-d_j)/s_j$ over all test snapshots and loads, including disconnected loads.
Opening accuracy is the fraction of outage snapshots in which the open branch is identified correctly. The false-alarm rate is the fraction of normal-service snapshots reported as outages.

\section{Results and Discussion}\label{sec:results}
\begin{figure}[!tb]
\centering\includegraphics[width=0.7\columnwidth]{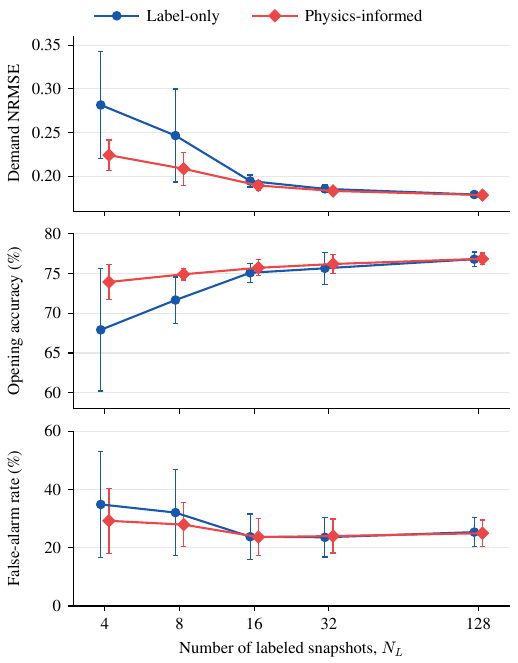}
\caption{Nine-bus feeder results by number of labeled snapshots ($N_L$). Markers are means over five runs. Bars extend one sample standard deviation above and below each mean.}
\label{fig:results}
\end{figure}
Fig.~\ref{fig:results} shows that physics-informed training improves opening accuracy most when few demand records are available.
With four complete demand records, adding meter readings to label-only training reduces demand NRMSE from 0.282 to 0.224, raises opening accuracy from 67.9\% to 73.9\%, and lowers the false-alarm rate from 34.9\% to 29.3\%.
With eight records, accuracy rises from 71.7\% to 74.9\% and the false-alarm rate falls from 32.1\% to 27.9\%.
In both cases, accuracy improves in all five runs.
With 16, 32, and 128 records, the mean accuracy gain is below one percentage point. In each of these cases, label-only training performs better in at least one run.

With four and eight records, the greatest accuracy gains occur in the coldest third of the cold-index range, averaging 8.5 and 6.6 percentage points, respectively.
In the warmest third, the false-alarm rate rises from 38.0\% to 39.0\% with four records and from 34.7\% to 38.0\% with eight.
Across the five values of $N_L$, the mean false-alarm rate for the physics-informed model ranges from 23.7\% to 29.3\%, so false indications of an opening remain frequent.

MP-Grid evaluates localization across six zones on the IEEE 34-bus feeder~\cite{mpgrid}. PowerBench allows multiple affected zones~\cite{powerbench}. A correct zone can contain several branches, so neither score is directly comparable with our opening accuracy.

\section{Conclusion}\label{sec:conclusion}
The proposed method combines demand predictions with sparse power and voltage measurements to locate an open branch and identify the loads it disconnects. On the synthetic nine-bus feeder, including historical meter readings in training improved localization accuracy most when complete demand records were scarce. Validation with field data is needed because the same power-flow model was used for simulation and estimation.

\bibliographystyle{IEEEtran}
\bibliography{references}

\end{document}